\documentclass[twocolumn,aps,prl,superscriptaddress, longbibliography]{revtex4-2}

\newcommand{\ac}{\alpha_{\textrm c}}

\newcommand{\tc}{t_{\textrm c}}

\newcommand{\Ni}{N_0}

\newcommand{\nd}{n_{\textrm{d}}}

\usepackage{physics}
\usepackage{braket}
\usepackage{graphicx} 
\usepackage{float}
\usepackage{dcolumn}
\usepackage{csquotes}
\usepackage{textgreek}
\usepackage{soul}
\usepackage[colorlinks=true,linkcolor = {blue}, citecolor = {blue}, urlcolor = {blue}]{hyperref}
\usepackage{xr}
\usepackage{xcolor}

\begin{document}

\title{Attractive elastic three-body interactions in $^7$Li}

\author{P.J.P. Kersbergen}
\email[Corresponding author:  ]{p.j.p.kersbergen@tue.nl}
\affiliation{Department of Applied Physics and Science Education, Eindhoven University of Technology, P. O. Box 513, 5600 MB Eindhoven, The Netherlands}
\author{D.J.M. Ahmed-Braun}
\affiliation{Theory of Quantum and Complex Systems, Physics Department, Universiteit Antwerpen, B-2000 Antwerpen, Belgium}
\author{S.J. Morris}
\affiliation{Cavendish Laboratory, University of Cambridge, J.J. Thomson Avenue, Cambridge CB3 0US, United Kingdom}
\author{C. Eigen}
\affiliation{Cavendish Laboratory, University of Cambridge, J.J. Thomson Avenue, Cambridge CB3 0US, United Kingdom}
\author{S.J.J.M.F. Kokkelmans}
\affiliation{Department of Applied Physics and Science Education, Eindhoven University of Technology, P. O. Box 513, 5600 MB Eindhoven, The Netherlands}
\date{\today}

\begin{abstract}
Elastic three-body interactions in atomic gases have remained experimentally elusive, and are subdominant and repulsive in universal theories.
In search of non-universal deviations that render these interactions observable, we investigate three-body scattering in $^7\mathrm{Li}$ using a recently developed coupled-channel approach with realistic interaction potentials.
We find that near zero-crossings of the two-body scattering length, elastic three-body scattering can deviate strongly in magnitude and sign from universal van der Waals theory.
Finally, we show that the collapse of a $^{7}$Li Bose--Einstein condensate is a promising experimental platform for observing such elastic three-body interactions.
\end{abstract} 

\maketitle

Universality, where emergent behavior is independent of microscopic details, is a cornerstone of physics~\cite{Stanley:1999,Laughlin:2000}.
A prominent example is the celebrated Efimov effect~\cite{Efimov:1970,Kraemer:2006,Zaccanti:2009,Pollack:2009,Gross:2009}, where the full three-body scattering spectrum exhibits discrete scaling symmetry, with the size of the smallest Efimov trimer set by the three-body parameter $a_{-}$~\cite{Braaten:2006,Naidon:2017,Greene:2017,DIncao:2018}.
Typically for alkali atoms, this parameter is proportional to the van der Waals length $r_\mathrm{vdW}$, which is known as Efimov--van der Waals universality~\cite{Berninger:2011,Wild:2012,Wang:2012a,Wang:2012b,Schmidt:2012,Naidon:2014,Johansen:2017,Mestrom:2017,Chapurin:2019,Kraats:2023,Etrych:2023,EfimovvdWuni}.

The strength of three-body scattering is captured by the complex scattering hypervolume $D$~\cite{Tan:2008,Mestrom:2019}, where $\mathrm{Re}[D]$ sets the elastic scattering and $\mathrm{Im}[D]$ the inelastic scattering, which determines the three-body recombination rate~\cite{Braaten:2006}.
For a weakly interacting ultracold Bose gas, elastic three-body interactions are predicted to have profound consequences for the equation of state, including the emergence of a quantum tricritical point~\cite{Zwerger:2019,Mestrom:2020} and quantum droplets stabilized by \mbox{$\mathrm{Re}[D]>0$}~\cite{Bulgac:2002,Bedaque:2003,Zwerger:2019,Mestrom:2020}.
Three-body contributions to the equation of state have been predicted for six decades~\cite{Wu:1959,Braaten:1999,Tan:2008},
%These effects have been predicted for six decades~\cite{Wu:1959,Braaten:1999,Tan:2008} 
but so far have remained experimentally elusive, since stronger elastic scattering goes hand-in-hand with increased three-body loss and associated heating~\cite{Braaten:2006,Mestrom:2019,Mestrom:2020}.
Typically, $D$ scales with the two-body $s$-wave scattering length, $a$, as $D\propto a^4$.
However, this scaling breaks down for $a\lesssim r_\mathrm{vdW}$, where $\mathrm{Im}[D]$ is non-universal \cite{Kraemer:2006,Fattori:2008,Berninger:2011,Shotan:2014,Lepoutre:2016} and $\mathrm{Re}[D]$ is, within universal van der Waals theory, repulsive and set by $r_\mathrm{vdW}$~\cite{Zwerger:2019,Mestrom:2020}.

It is often when a universal description breaks down, and the microscopic details become relevant, that novel phenomena emerge~\cite{Berry:2002}.
For instance, the Efimov--van der Waals universality is broken in $^{7}$Li, and $a_{-}$ is not set by the universal prediction~\cite{Petrov:2004, Pollack:2009,Gross:2009, Gross:2010,Gross:2010b, Gross:2011, Dyke:2013, Langmack:2018, Kraats:2023}.
Here, the van der Waals energy $E_\mathrm{vdW} = \hbar^2/(m r_\mathrm{vdW}^2)$, where $m$ is the atom mass, is comparable to the channel spacing and three-body spin exchange leads to non-universal contributions to $\mathrm{Im}[D]$~\cite{Mestrom:2020, Li:2022, Secker:2021a, Kraats:2023, Kraats:2024a}.
This \textit{lithium few-body puzzle} was only understood once three-body spin exchange and realistic interaction potentials were taken into account in coupled-channel calculations~\cite{Julienne:2014,Kraats:2024a,Kraats:2024b,Yudkin:2023}.

This raises the question whether elastic three-body interactions are affected by non-universal behavior and if this can make their consequences more observable.
A recent study of $^{39}\mathrm{K}$ predicted deviations from the universal prediction for $\mathrm{Re}[D]$, but in regimes where two-body scattering dominates over three-body for typical experimental densities~\cite{Kersbergen:2026}.

\begin{figure}[b!]
\centerline{\includegraphics[width=1\columnwidth]{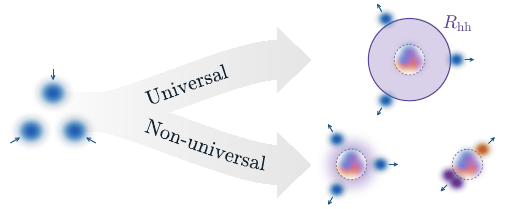}}
\caption{
Illustration of atomic three-body scattering in the weakly interacting regime.
For universal elastic scattering, the short-range spin-exchange physics (colored swirl) is not probed, and there is an effective hard-hyperspherical radius $R_{\mathrm{hh}}$ universally set by the van der Waals length $r_{\mathrm{vdW}}$~\cite{DIncao:2018,Mestrom:2020}.
In $^{7}$Li, there is no well-defined $R_{\mathrm{hh}}$ since the channel spacing is comparable with the van der Waals energy $E_\mathrm{vdW}$ and the elastic scattering is sensitive to the short-range physics, making it non-universal.
Inelastic scattering, which sets the three-body loss rate, necessarily probes bound states in the short-range (spin-exchange) regime and is therefore always non-universal.
In the inelastic case, the final states need not conserve single-particle spin (indicated by the particle colors).}
\label{fig1}
% \vspace{-1em}
\end{figure}

\begin{figure*}[t]
\centerline{\includegraphics[width=1\textwidth]{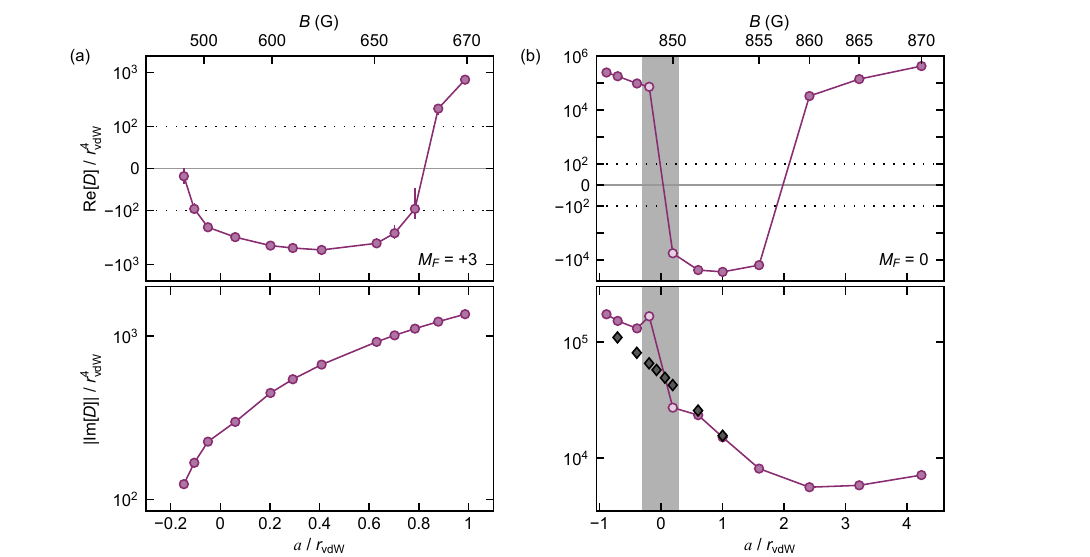}}
\caption{
Attractive elastic three-body scattering near zero-crossings of the two-body $s$-wave scattering length $a$.
The scattering hypervolume $D$ for $^7$Li, where $\mathrm{Re}[D]$ is the elastic scattering strength and $|\mathrm{Im}[D]|$ the inelastic one.
%, which determines the three-body loss rate.
We calculate $D$ for the spin-polarized systems (a) $M_F=+3$ ($\ket{f,m_f}=\ket{1,1}$) and (b) $M_F = 0$ ($\ket{1,0}$), and plot versus $a/r_\mathrm{vdW}$, with the top (non-linear) axes giving the corresponding magnetic $B$-field values.
Here the vertical axes are logarithmic, except between the dotted lines for $\mathrm{Re}[D]$, where they are linear.
Note that the shaded area in (b) corresponds to values of $a$ where our two-body method for this zero-crossing becomes unstable, and the gray diamonds show calculations from a different approach~\cite{Kraats:2024a, Kraats:2024b} that does not have this artifact (but does not give $\mathrm{Re}[D]$, see also~\cite{Kersbergen:2026}).
%These data are from FMS calculations with with $l_{\mathrm{max}}=4$ (see End Matter for details).
}
\label{fig:lithiumD}
\vspace{-1em}
\end{figure*}

In this Letter, we investigate $^7\mathrm{Li}$ and show that near a zero-crossing the strength of elastic three-body scattering is strongly non-universal and attractive, with profound implications for the ground-state Bose gas (see Fig.~\ref{fig1}).
For two different spin-polarizations, we compute the complex scattering hypervolume $D$~\cite{Kersbergen:2026} around a zero-crossing.
Finally, we show that these attractive elastic three-body interactions leave clear signatures in the collapse dynamics of a Bose--Einstein condensate.

Following Ref.~\cite{Kersbergen:2026}, we use realistic singlet and triplet Born--Oppenheimer interaction potentials~\cite{Julienne:2014} to compute the scattering hypervolume $D$ for $^7\mathrm{Li}$. 
For dilute gases, $D$ is formally defined via \cite{Tan:2008, Mestrom:2019, Kersbergen:2026}
\begin{equation}
    \begin{split}
        &\frac{3D}{(2\pi)^6m\hbar^4} =  \lim_{k,p\to0}\sum_{\alpha=1}^3\Bigg(\braket{kp;\bar{C}c|U^{\mathrm{nd}}_{\alpha0}|00;\bar{C}c} \\
        & \qquad+ \frac{9a}{8\pi}\frac{\partial^2}{\partial k^2}\braket{k;\bar{C}|\mathcal{T}_\alpha(0)|0;\bar{C}}\Bigg),
    \end{split}
\end{equation}
where $k$ is the dimer momentum and $p$ the atom-dimer one.
The operator $U_{\alpha 0}$ is a three-body transition operator connecting the incoming three-atom channel to a final state in which the pair $\alpha$ interacts and the remaining atom is a spectator~\cite{AGScomment}.
The incoming channel state $\ket{\bar{C}c}$ consists of a symmetrized two-body state $\ket{\bar{C}}$ and the spectator atom in state $\ket{c}$ ~\cite{Kraats:2024b}.
The first term on the right-hand side is the $s$-wave matrix element for three-body scattering, where diverging two-body events are already subtracted, indicated by the superscript $^\mathrm{nd}$.
The second term subtracts the residual (non-diverging) two-body term to isolate the three-body interactions, in which the operator $\mathcal{T}_{\alpha}$ denotes the two-body transition matrix associated with the interacting pair $\alpha$.

We consider two different spin-polarized three-body systems of $^7\mathrm{Li}$, one with total spin projection $M_F=+3$ and one with $M_F=0$.
In the hyperfine basis $\ket{f,m_f}$, where $f$ is the hyperfine spin and $m_f$ its quantum number, $M_F=+3$ corresponds to $\ket{1,1}$ and $M_F=0$ to $\ket{1,0}$.
Note that these systems have previously exhibited non-universal inelastic three-body scattering~\cite{Gross:2011,Shotan:2014,Kraats:2024a,Yudkin:2024}.
We investigate the zero-crossing near $B=544\,$G of the $M_F=+3$ system~\cite{Pollack:2009b} and near $B=850\,$G of the $M_F=0$ system~\cite{Shotan:2014}.
We perform a full multichannel spin (FMS) model calculation, which captures the multichannel nature and spin-exchange~\cite{Secker:2021a,Secker:2021b,Li:2022,Kraats:2024a}.  

In Fig.~\ref{fig:lithiumD}, we present the calculated $D$ for both systems, showing both real (elastic) and imaginary (inelastic) parts.
As in previous work \cite{Li:2022,Kersbergen:2026}, the FMS calculations have been performed at a partial wave cutoff of $l_{\mathrm{max}}=4$.
We have checked the convergence of ${\rm Re}[D]$ for both spin systems, using additional FMS calculations at higher $l_{\mathrm{max}}$ (see End Matter).

Note that we limit our calculations to $|a|\geq 0.05\;r_\mathrm{vdW}$, since our method is numerically unstable near $a \to 0$ and leads to an unphysical resonance-like feature~\cite{Kersbergen:2026}.
Interestingly, these numerical deviations happen even at $|a| \approx 0.2 r_\mathrm{vdW}$ in the $M_F=0$ system, indicated by the shaded area.
By using inelastic scattering calculations with a complementary approach~\cite{Kraats:2024a, Kraats:2024b} (cf.~gray diamonds), we show that these deviations are indeed an artifact~\cite{Kersbergen:2026}.

The fact that full coupled-channel calculations show that $\mathrm{Re}[D]$ becomes negative for both spin systems, without the need of a three-body resonance, is striking~\cite{Mestrom:2020}.
The non-universal nature is a result of the rich and accessible multichannel structure, since the relatively large $E_{\mathrm{vdW}}/\hbar\approx2\pi\times 0.5$\,GHz of $^7\mathrm{Li}$ is comparable to its hyperfine splitting $\Delta E_\mathrm{hf}/\hbar\approx2\pi\times0.8$\,GHz~\cite{Secker:2021a, Li:2022} (see also~\cite{Tempest:2023,Yudkin:2024}).
The possibility of \mbox{$\mathrm{Re}[D] < 0$} fundamentally changes the phase diagram of a Bose gas~\cite{Zwerger:2019,Zwerger:2024}, and leads to a novel Townes-like soliton in one-dimensional systems~\cite{Abdullaev:2005,Fersino:2008,Nguyen:2024}.

For $^7$Li, true three-body spin exchange is necessary to describe the full inelastic three-body behavior \cite{Kraats:2024a}, and for the $M_F=+3$ system this is also true for elastic scattering.
On the contrary, elastic scattering can be sufficiently described with two-body spin-exchange at the zero-crossing for $M_F=0$ considered here (see End Matter).
Notably, this zero-crossing, which lies between two Feshbach resonances, also has a greatly enhanced three-body interaction strength, about one to two orders of magnitude larger than for the $M_F = +3$ one~\cite{Shotan:2014}.

\begin{figure}[t!]
\centerline{\includegraphics[width=1\columnwidth]{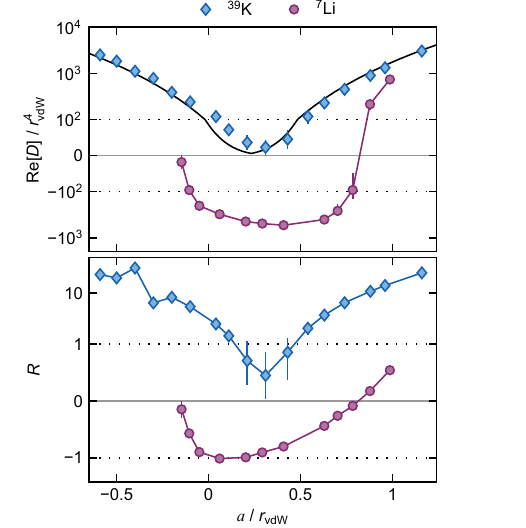}}
\caption{
Breakdown of van der Waals universality.
Plot of $\mathrm{Re}[D]$ (top) and $R = \mathrm{Re}[D]/|\mathrm{Im}[D]|$ (bottom) versus $a/r_\mathrm{vdW}$ for $^7$Li ($M_F = +3$ near $B=544\,$G, circles) and $^{39}$K~\cite{Kersbergen:2026} ($M_F = +3$ near $B=350\,$G, diamonds).
Here the vertical axes are linear between the dotted lines and logarithmic outside them.
For comparison, we show the universal van der Waals theory~\cite{Mestrom:2020} (solid black line).
$^7$Li violates the universal theory and, near $a=0$, $R$ has the opposite sign compared to these $^{39}$K data.
}
\label{fig3}
\vspace{-1em}
\end{figure}

In Fig.~\ref{fig3}, we compare $\mathrm{Re}[D]$ and $R={\rm Re}[D]/|{\rm Im}[D]|$ between $^7$Li, $^{39}$K, and the universal van der Waals prediction~\cite{Mestrom:2020}.
For $a \approx 0$, experimental measurements of ${\rm Im}[D]/r_{\mathrm{vdW}}^4$ range between $\approx 60$ and $10^4$~\cite{Kraemer:2006,Fattori:2008,Berninger:2011,Shotan:2014,Lepoutre:2016}, so together with the universal $\mathrm{Re}[D]$ of Ref.~\cite{Mestrom:2020} this predicts $0 \lesssim R \lesssim 2$.

Near $a=0$, $|R|$ is small, so that any system sufficiently dense for ${\rm Re}[D]$ to have observable effects is short lived~\cite{ImDStrong}.
For a first observation of these interactions, one should thus forsake equilibrium and search for evidence in the dynamics or remnants of a transient high-density state.
In particular, the collapse dynamics of a Bose--Einstein condensate have been numerically shown to be highly sensitive to $R$~\cite{Morris:2025}, and the non-universal characteristics of $^{7}$Li that we predict make it a prime candidate for the observation of elastic three-body interactions.

At low temperatures and for weak interactions, the gas is described by a nonlinear Schr\"odinger equation
\begin{equation}
  i\hbar\,\partial_t\Psi = \left[-\frac{\hbar^2}{2m}\nabla^2
  + g_a|\Psi|^2
  + g_D|\Psi|^4\right]\Psi ,
  \label{eq:nlse}
\end{equation}
where we have assumed a uniform potential, $\Psi(r,t)$ is the condensate wavefunction, with particle density $n = |\Psi|^2$, $g_a=4\pi\hbar^2 a/m$, and $g_D=\hbar^2D/(2m)$.

We consider $\Ni$ atoms in the ground state of a spherical box~\cite{boxComment} of diameter $L$ around $g_a=0$, with $|g_D| n^2 \ll \hbar^2/(mL^2)$.
The kinetic energy is $\propto N_0/L^2$ and the interaction energy is (neglecting the small $\propto g_DN_0^3/L^6$ term) $\propto g_aN_0^2/L^3$ so that collapse is prevented by a kinetic energy barrier for slightly negative $g_a$.
To initiate collapse, $a$ is quenched at $t=0$ from above to below the critical interaction strength $a_{\rm c}=\ac\times L/(8\pi \Ni)$ with $\ac \approx -4$, at which point the kinetic energy barrier disappears and the condensate begins to collapse~\cite{Ruprecht:1995,Kagan:1996,Sackett:1999,Gerton:2000,Donley:2001,Roberts:2001,Eigen:2016,exactac}.

Following Ref.~\cite{Zakharov:1972}, assuming ${\rm Re}[g_D]=0$, the central density would diverge in finite time, if not for three-body recombination, which halts the collapse once the density is sufficiently high\cite{nacubedComment}.
The peak density reached, denoted $\nd$, is given by $|g_a| \nd \sim |{\rm Im}[g_D]| \nd^2$~\cite{Kosmatov:1991,Kagan:1996,Kagan:1997,Kagan:1998,Saito:2001,Morris:2025}.

\begin{figure}[t!]
\centerline{\includegraphics[width=1\columnwidth]{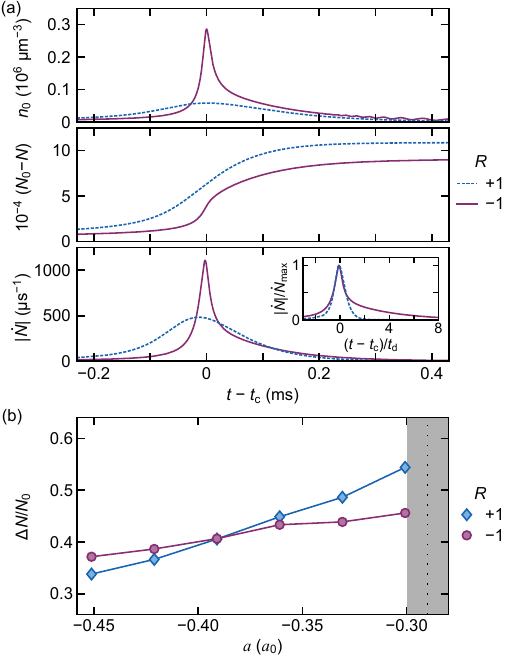}}
\caption{
Signatures of elastic three-body interactions in a condensate collapse.
Following Ref.~\cite{Morris:2025}, we simulate the collapse of $\Ni = 2 \times 10^5$ atoms in the ground state of a box of diameter $L=20\,$\textmu m at $a \approx -0.27a_0$ (just above the collapse threshold $a_\mathrm{c}\approx -0.29a_0$~\cite{Eigen:2016}) with $\rm{Im}[D]/r_\mathrm{vdW}^4=-260$.
(a) Dynamics following a quench to $a=-0.3a_0$ for $R=-1,+1$.
Here, $n_0$ is the central density, $N$ the atom number, $|\dot{N}|$ the loss rate, and $\tc$ the time $n_0$ first peaks.
In the inset, we normalize time by $t_\mathrm{d}$, the full-width half-maximum of the peak in $|\dot{N}|$, and the loss rate by $\dot{N}_\mathrm{max}$, the maximal value of $|\dot{N}|$.
Repulsive elastic three-body interactions reduce the maximal $n_0$, increase the total atom loss during the collapse event $\Delta N$, and reduce $|\dot{N}_\mathrm{max}|$.
For $R=-1$ there is pronounced hotspot behavior, in which the dense core persists after the initial density peak and the loss is prolonged (see inset)~\cite{Zakharov:1981,Malkin:1988,Vlasov:1989,Zakharov:1989,Malkin:1990,Kosmatov:1991,Lemesurier:2000,Zakharov:2012,Morris:2025}.
For $R=1$, the hotspot behavior is non-existent.
(b) $\Delta N/N_0$ versus $a$, showing that the experimentally accessible $\Delta N/N_0$ can readily distinguish $R=\pm1$.
}
\label{fig4}
\vspace{-1em}
\end{figure}

In Fig.~\ref{fig4}(a), for a set of realistic experimental parameters ($\Ni=2 \times 10^5$, $L=20\,$\textmu m, $a=-0.3a_0$~\cite{Pollack:2009b}) and $\mathrm{Im}[D]/r_\mathrm{vdW}^4 = -260$ (see Fig.~\ref{fig:lithiumD}) we illustrate how the sign of $R$ dramatically changes the collapse dynamics, taking $R=\pm1$ as representative examples.
We plot the evolution of the central density $n_0$ (top), the loss $N_0 - N$ (middle) and the loss rate $\dot{N}$ (bottom).
Here, $\tc$ is the time $n_0$ first peaks, $t_\mathrm{d}$ the full-width half-maximum of the peak in $|\dot{N}|$, and $\dot{N}_\mathrm{max}$ the maximal value of $|\dot{N}|$.

Repulsive elastic three-body interactions slow the collapse once $|g_a| n_0 \sim |{\rm Re}[g_D]|n_0^2$ and a lower $\nd$ is reached, whereas attractive ones accelerate the approach to singularity and a higher $\nd$ is reached.
Note that the fractional loss for $t < \tc$ decreases with $\nd$ and the maximal loss rate reached increases with $\nd$.

For $R=-1$ there is pronounced hotspot behavior, in which the dense core persists after the initial density peak, and the loss is prolonged (see inset)~\cite{Zakharov:1981,Malkin:1988,Vlasov:1989,Zakharov:1989,Malkin:1990,Kosmatov:1991,Lemesurier:2000,Zakharov:2012,Morris:2025}; this hotspot behavior is absent for $R=1$.
By leveraging nondestructive imaging techniques~\cite{Andrews:1996,Meppelink:2010,Gajdacz:2013} to monitor the same cloud as it collapses, or by preparing samples with a small $\Ni$ uncertainty~\cite{Gajdacz:2016} (to minimize shot-to-shot variations in $\tc$), it should be possible to experimentally resolve these changes.

In Fig.~\ref{fig4}(b), we show that the total atom loss during the collapse event, $\Delta N$, is also sensitive to $R$.
Previously, $\Delta N/N_0$ was measured using $^{39}$K with varying $N_0$, $L$, and $a$, and $\Delta N/N_0$ was found to be a universal function of $1/(N_0 a^2)$~\cite{Eigen:2016,Morris:2025}.
This universality is expected in the absence of hotspot behavior, consistent with the $R \approx 2$ predicted for $^{39}$K~\cite{Kersbergen:2026}, but would be broken for $^7$Li with $R\approx-1$~\cite{Morris:2025,expComment}.

In conclusion, we have shown that elastic three-body scattering in $^7$Li can become strongly non-universal and attractive.
Our predictions show a promising path toward the experimental observation of these elastic three-body interactions.
More generally, solving the quantum \emph{three-body problem}, with full coupled-channel calculations, could reveal accessible regimes where the elastic three-body interaction dominates over the inelastic one.

In the future, it would be interesting to study the implications of these attractive interactions for the ground-state Bose gas.
For instance, $\mathrm{Re}[D]<0$ prevents forming quantum droplets stabilized by elastic three-body interactions and the emergence of a tricritical point near $a=0$~\cite{Zwerger:2019,Zwerger:2024}.
Additionally, the order of magnitude enhancement of ${\rm Re}[D]$ for $M_F = 0$ promises three-body-dominated regimes at lower densities.
In one dimension, the three-body term is a critical non-linearity, and attractive three-body interactions could lead to the collapse of bright matter-wave solitons above a critical atom number~\cite{Abdullaev:2005,Fersino:2008,Nguyen:2024}.
Finally, systems with suppressed three-body losses, such as microwave-shielded molecules~\cite{Karman:2018, Schindewolf:2022}, are interesting candidates for study due to an increased $R$ and hence visibility of elastic three-body effects.

\begin{acknowledgments}
We thank Jasper van de Kraats, Lev Khaykovich, and Jing-Lun Li for fruitful discussions. D.A.-B. acknowledges funding from the Research Foundation-Flanders via a postdoctoral fellowship (Grant No. 1222425N). C.E. acknowledges support from the Royal Society (URF/R1/261565). S.K. acknowledges financial support from the Dutch Ministry of Economic Affairs and Climate Policy (EZK), as part of the QDNL program. The coupled-channel calculations presented in this work were performed on the TU/e Umbrella HPC cluster and the Dutch national supercomputer Snellius, with support from the Eindhoven Supercomputing Center and SURF. 
\end{acknowledgments}

%\bibliography{References}

\begin{thebibliography}{98}
\bibitem [{ImD()}]{ImDStrong}%
  \BibitemOpen
  \href@noop {} {}\bibinfo {note} {This can be seen within the mean-field approximation [see Eq.~(\ref{eq:nlse})] as $|R| = 1$ means that the elastic term imprints a phase of just $0.5\,$rad while the density decreases by a factor $e$.}\BibitemShut {Stop}%
\bibitem [{exa()}]{exactac}%
  \BibitemOpen
  \href@noop {} {}\bibinfo {note} {Note that the exact value of $a_{\rm c}$ is sensitive to the exact trapping potential and, given our $|R|\lesssim 2$ near $a=0$, there is always three-body loss and heating whenever $\mathrm{Re}[D]$ is relevant. This means measurements of $a_{\rm c}$ sufficiently precise to observe $\mathrm{Re}[D]$ are challenging.}\BibitemShut {Stop}%
\bibitem [{exp()}]{expComment}%
  \BibitemOpen
  \href@noop {} {}\bibinfo {note} {Note that the experimental values of $\Delta N$ with $^{39}$K~\cite{Eigen:2016} are consistent with the numerical ones for both $R = 0$ and $R=2$~\cite{Morris:2025}.}\BibitemShut {Stop}%
\end{thebibliography}
%BBL file copied in%%%
%

\appendix
\section{End Matter}\label{sec:endmatter}
\begin{figure*}[t!]
    \centerline{\includegraphics[width=1\textwidth]{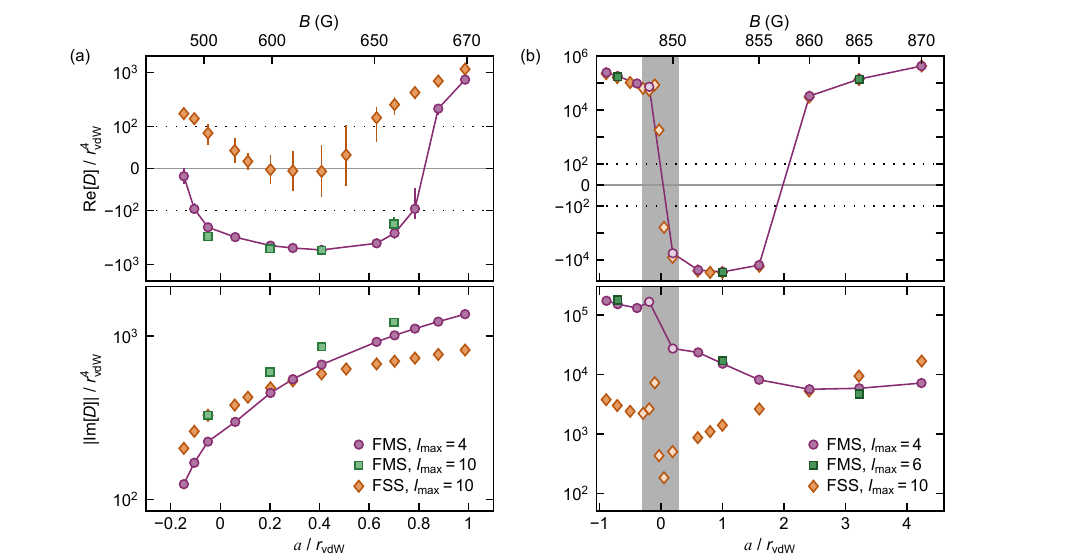}}
    \caption{
Comparing different spin-exchange models.
We plot the scattering hypervolume of $^{7}\mathrm{Li}$ for the (a) $M_F=+3$ and (b) $M_F=0$ systems versus $a/r_\mathrm{vdW}$, with the corresponding magnetic $B$-field values on the top axes.
We show the data from Fig.~\ref{fig:lithiumD} (circles) alongside both FMS and FSS (see text) calculations at higher $l_{\mathrm{max}}$.}
     \label{fig:lithiumcomplete}
\end{figure*}

\emph{Role of spin-exchange and convergence}---
The effect of three-body spin exchange~\cite{Wang:2014,Wolf:2017,Chapurin:2019,Haze:2022} on elastic three-body scattering can be isolated using the fixed-spectating-spin (FSS) approximation~\cite{Secker:2021a,Secker:2021b,Kraats:2024a}. The FSS approximation truncates the spin basis and neglects three-body spin exchange by keeping the spin of one (spectating) atom fixed, while still allowing for two-body spin exchange.

In Fig.~\ref{fig:lithiumcomplete}, we compare the data from Fig.~\ref{fig:lithiumD} to FSS data and additional FMS data with a higher partial wave cutoff $l_{\mathrm{max}}$, to demonstrate that our calculations have essentially converged.
This shows that full three-body spin-exchange is necessary to capture ${\rm Re}[D]$ for the $M_F=+3$ system.
Curiously, for the $M_F=0$ system, two-body spin-exchange already captures the non-universal nature of ${\rm Re}[D]$.

\begin{figure}[t!]
\centerline{\includegraphics[width=1\columnwidth]{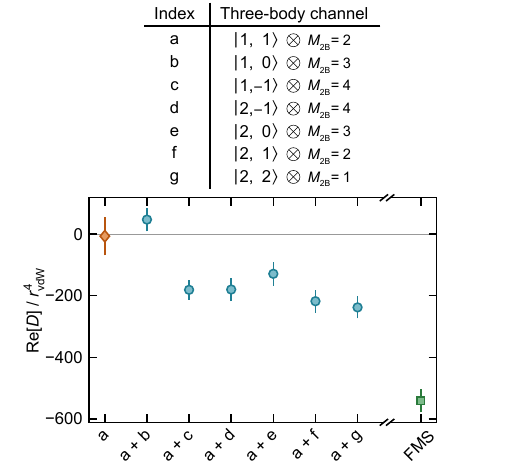}}
    \caption{Investigating the three-body spin exchange. The calculated scattering hypervolume of $^7\mathrm{Li}$ with spin projection $M_F=+3$ at $a=0.4\,r_{\mathrm{vdW}}$, where we consider different admixtures of three-body spin-exchange channels (indicated in the legend). Only using the three-body channel a corresponds to the FSS approximation. The circles correspond to the OPS method, which is the FSS approximation with one additional channel.
    All calculations are with $l_{\mathrm{max}}=10$.}
    \label{fig:OPSlithium}
\end{figure}

To further investigate the three-body spin exchange in the $M_F=+3$ system, we use the optimized spin model (OPS)~\cite{Li:2022} to extend the FSS approximation with one additional channel, which allows us to single out the contribution of spin exchange into this additional channel.
In Fig.~\ref{fig:OPSlithium} we present the resulting $\mathrm{Re}[D]$ for different sets of additional channels at the point where $\mathrm{Re}[D]$ is most negative ($a\approx0.
4\,r_{\mathrm{vdW}}$, $B=630$\,G).
Interestingly, we find that there is no single three-body channel that causes the difference between FMS and FSS, but rather that all the accessible channels (apart from b) lead to similar differences.
This is similar to Ref.~\cite{Kraats:2024a}, where the effect of spin-exchange was analyzed for inelastic scattering with spin-propensity rules, which hold in the Paschen--Back regime. There it was shown that the $M_F=+3$ system has multiple prominent recombination pathways into dimers with various two-body spin projections $M_{\rm 2B}$ (especially dimers in the f and g channel).

\end{document}